\documentclass[manuscript,screen,nonacm]{acmart}

\usepackage{tikz}
\usetikzlibrary{positioning, fit, arrows.meta, backgrounds, calc}

\AtBeginDocument{%
  }

\setcopyright{none}
\copyrightyear{2026}
\acmYear{2026}
\begin{document}

%%
%% The "title" command has an optional parameter,
%% allowing the author to define a "short title" to be used in page headers.
\title{K\={A}DI: Knowledge \& Ability Deployment Infrastructure}

%%
%% The "author" command and its associated commands are used to define
%% the authors and their affiliations.
%% Of note is the shared affiliation of the first two authors, and the
%% "authornote" and "authornotemark" commands
%% used to denote shared contribution to the research.
\author{Kassi Nzalasse}
\email{knzalasse@smu.edu}
\orcid{0009-0003-4359-9068}
\affiliation{%
  \institution{Southern Methodist University}
  \city{Dallas}
  \state{Texas}
  \country{USA}
}

\author{Hunjae Lee}
\email{hunjael@smu.edu}
\orcid{0009-0007-8570-0899}
\affiliation{%
  \institution{Southern Methodist University}
  \city{Dallas}
  \state{Texas}
  \country{USA}
}

\author{Corey Clark}
\email{coreyc@smu.edu}
\orcid{0000-0003-0129-9270}
\affiliation{%
  \institution{Southern Methodist University}
  \city{Dallas}
  \state{Texas}
  \country{USA}
}
%%
%% By default, the full list of authors will be used in the page
%% headers. Often, this list is too long, and will overlap
%% other information printed in the page headers. This command allows
%% the author to define a more concise list
%% of authors' names for this purpose.
\renewcommand{\shortauthors}{Nzalasse et al.}

%%
%% The abstract is a short summary of the work to be presented in the
%% article.
\begin{abstract}
As AI agents take on more of the scientific research
lifecycle, the range of infrastructure they need grows
with them. Integrating each new capability costs
engineering time, fills the agent's context with
competing tool descriptions, and produces work with
limited reusability across the lab. This paper presents K\={A}DI (Knowledge and Ability
Deployment Infrastructure), an open-source, distributed
infrastructure where capabilities published by one
researcher become discoverable and invocable by
collaborators and their agents through a single
interface, with publisher-controlled visibility. We
demonstrate K\={A}DI on three ongoing research projects,
each in a different domain, using the same
infrastructure instance for all three. Across all
workflows, the agent's integration surface
remained constant while the capabilities behind it grew from a
single storage backend to dynamically provisioned GPU
compute to a psychometric experiment with 14,400
controlled trial responses from language models.
Together, the three deployments show that work published to the
infrastructure persists and accumulates across workflows,
that distinct agents build on each other's stored
results without explicit coordination, and
that the shared substrate expands the set of research
questions a lab can feasibly pursue. Experiment
descriptions and execution traces are included
as supplementary materials. The K\={A}DI source
code is publicly available.
\end{abstract}

%%
%% The code below is generated by the tool at http://dl.acm.org/ccs.cfm.
%% Please copy and paste the code instead of the example below.
%%


%%
%% Keywords. The author(s) should pick words that accurately describe
%% the work being presented. Separate the keywords with commas.

%%
%% This command processes the author and affiliation and title
%% information and builds the first part of the formatted document.
\maketitle

% =============================================================================
% PAPER BODY
% =============================================================================

\section{Introduction}
\label{sec:introduction}

Artificial intelligence is reshaping how scientific research
is conducted. Autonomous agents have planned and carried out
chemical syntheses in cloud
laboratories~\cite{Boiko2023}, composed specialized
chemistry tools for synthesis
planning~\cite{Bran2024}, and generated a research manuscript that passed peer
review~\cite{Lu2026,Yamada2025}. Recent surveys trace a trajectory in which agents move
beyond individual tasks to orchestrate entire research
cycles, from generating hypotheses through designing and
running experiments to refining
results~\cite{Wei2025FromAF}. As agents take on more of
the research lifecycle, however, they require access to
increasingly heterogeneous infrastructure: databases for
persistent storage, compute providers for GPU-intensive
training, model services for inference, and domain-specific
instruments~\cite{Pauloski2025EmpoweringSW}. Each new
infrastructure capability an agent needs typically requires
its own SDK, its own authentication, and its own allocation
of the agent's limited context
window~\cite{Nie2025LargeLM,
labate2025solvingcontextwindowoverflow}.

Scientific research is inherently
collaborative~\cite{Wuchty2007}, and this collaboration
increasingly involves not just other researchers but
autonomous agents from different providers operating across
shared
infrastructure~\cite{Wei2025FromAF,Guo2024LargeLM}. When
a second researcher's agent needs to build on the first
researcher's work, conventions that were implicit become
opaque, tool configurations that were local become
inaccessible, and the cost of onboarding a new participant
grows with every capability already in place.
Standardization efforts such as the Model Context
Protocol~\cite{hou2025modelcontextprotocolmcp,
Ehtesham2025ASO} have made meaningful progress toward
uniform tool interfaces, and questions of multi-tenant
capability sharing, distributed deployment, and horizontal
scaling are active areas of development in the protocol
ecosystem~\cite{Adimulam2026TheOO}. Chan et
al.~\cite{chan2025infrastructure} formalize the broader
category of \emph{agent infrastructure}, identifying
attribution, interaction shaping, and harm remediation
as functions such infrastructure must serve. A parallel
concern is that per-agent integration may narrow what
gets explored: when each researcher's tools are siloed,
agents default to whatever capabilities their individual
integration provides, and the collective breadth of
inquiry
contracts~\cite{Messeri2024ArtificialIA,Hao2026}. In a
research lab where each agent is integrated against the
capabilities its researcher needs, the unit of
contribution becomes the workflow that researcher built,
and workflows do not compose. A capability published once and reachable by every
participant on the network is a different kind of
contribution: it accumulates.

This paper presents K\={A}DI (Knowledge and Ability Deployment
Infrastructure), an open-source, distributed
infrastructure that makes capabilities published by one
researcher discoverable, composable, and invocable by
collaborators and their agents through a single
interface, with publisher-controlled visibility. K\={A}DI does not replace the systems researchers
already use; it sits beneath them. Agent
frameworks~\cite{Wu2023AutoGen,Hong2023MetaGPT,qian-etal-2024-chatdev},
biomedical research ecosystems such as
ToolUniverse~\cite{gao2025democratizingaiscientistsusing},
federated research platforms such as
Academy~\cite{Pauloski2025EmpoweringSW}, and
decentralized compute
marketplaces~\cite{akash-network,akash-econ-2020} can
all register as capabilities on the broker. Once
registered, they become reachable by every connected
participant through the same invocation.
K\={A}DI does not prescribe how agents reason, plan, or model;
it provides the substrate on which any agent or framework
composes capabilities published by anyone on the network.

We demonstrate K\={A}DI on three ongoing research
projects in different domains, using the same
infrastructure instance for all three. The
infrastructure exposed a constant integration
surface (one broker connection, one invocation
pattern, one identity) while
the capabilities behind it spanned storage, dynamically
provisioned compute, and model inference across multiple
providers. One collaborator's research direction exists because
the infrastructure made it tractable; it now stands
co-equal in a grant proposal rather than listed as
future work.

Our contributions are as follows:

\begin{enumerate}
  \item A multi-tenant infrastructure model in which
    capabilities published by one researcher become
    discoverable, composable, and invocable by every
    agent on the network, while existing agent frameworks
    can connect to the broker as participants rather than
    being replaced.
  \item A distributed transparency model in which
    abilities running locally, in the cloud, or on
    third-party infrastructure are reachable through one
    consistent interface, without the agent needing to
    know where they run.
  \item A cross-language ability system in which abilities
    written in different programming languages are loaded
    and invoked through a single, language-agnostic
    interface.
  \item A governance model in which every broker-mediated
    invocation is cryptographically attributable to a
    persistent agent identity, capabilities are published
    under publisher-controlled visibility scopes, and the
    entire stack can be self-hosted and operated
    air-gapped without dependency on any third-party
    service.
\end{enumerate}

Section~\ref{sec:cases} demonstrates these
contributions across three deployments on a single
shared broker:
capability accumulation across workflows (Case~1),
cross-agent continuity across three model providers
(Case~2), and a research arm enabled because the
collaborator could compose capabilities published by
other lab members (Case~3).
Section~\ref{sec:composition} reports the discovery
surface across all five runs.

\section{Related Work}
\label{sec:related-work}

\paragraph{Agent frameworks assume co-location.}
Advances from the transformer
architecture~\cite{Vaswani2017AttentionIA} through in-context
learning at scale~\cite{NEURIPS2020_1457c0d6}, instruction
following~\cite{DBLP:conf/nips/Ouyang0JAWMZASR22}, and
chain-of-thought
reasoning~\cite{NEURIPS2022_9d560961} have enabled a generation
of LLM-based agent frameworks. Wang et
al.~\cite{Wang2026MAS} distinguish classical multi-agent
systems~\cite{DBLP:books/daglib/0023784} from this new class,
in which agents leverage the reasoning capabilities of large
foundation
models~\cite{DBLP:journals/corr/abs-2303-08774}. The resulting agent
frameworks~\cite{Wu2023AutoGen,Hong2023MetaGPT,qian-etal-2024-chatdev,Guo2024LargeLM}
have advanced planning, tool
use~\cite{Yao2022ReAct,Schick2023Toolformer,Qin2024ToolLearning},
memory, and multi-agent coordination considerably. These
systems are designed, however, for a single researcher 
orchestrating agents within one context: capabilities built for
one project do not become available to agents in another, and
the integration a researcher performs for their workflow is not
reusable by colleagues. Wang et al.\ identify the deployment of
multi-agent systems across heterogeneous environments as an open
research direction, noting that architectures for distributing
agents and their capabilities across devices and cloud
infrastructure remain underexplored.

\paragraph{Communication protocols solve part of the problem.}
Several protocols have emerged to standardize how agents access
tools. The Model Context Protocol (MCP) provides a JSON-RPC
client-server interface for tool
invocation~\cite{hou2025modelcontextprotocolmcp,Hasan2025ModelCP}.
The Agent-to-Agent Protocol (A2A) adds peer-to-peer task
delegation via capability-based Agent Cards, and the Agent
Network Protocol (ANP) extends to decentralized discovery using
W3C identifiers~\cite{Ehtesham2025ASO}. Together, these
protocols address complementary tiers of agent
communication~\cite{Adimulam2026TheOO}. MCP’s architecture
operates on one-to-one connections between a client and a
server: each agent must establish and maintain a direct
connection to every server whose tools it needs. This design
serves single-user tool integration well but does not inherently
provide tenant isolation, horizontal scaling through a shared
coordination point, or a distributed identity model for
authentication across organizational boundaries. An empirical
study of 1,899 open-source MCP servers found that 7.2\% contain
security vulnerabilities and 5.5\% are susceptible to tool
poisoning~\cite{Hasan2025ModelCP}, underscoring that governance
and trust mechanisms for shared tool ecosystems are still
developing.

\paragraph{Tool surfaces grow faster than agents can navigate
them.}
As tool catalogs grow, agent performance degrades.
Tool selection accuracy drops sharply as catalogs grow
into the
thousands~\cite{Nie2025LargeLM,Qin2023ToolLLM}, large
tool responses can overflow the context
entirely~\cite{labate2025solvingcontextwindowoverflow},
and irrelevant tool information induces incorrect
reasoning through what Roig~\cite{Roig2025HowDL}
identifies as context pollution. Existing solutions
(retrieval, graph-structured discovery, selective
inclusion) assume a single user curating a known tool
set~\cite{Qin2023ToolLLM,Nie2025LargeLM,labate2025solvingcontextwindowoverflow}.
The problem compounds when researchers want to share
capabilities: every tool a new contributor publishes becomes
visible to every agent on the shared infrastructure, and the
literature documents significant performance degradation at
catalog sizes well within reach of a small research
group~\cite{Nie2025LargeLM,Liu2023LostIT}. Per-agent retrieval
helps individual agents; the architectural question of how to
keep a growing, multi-contributor tool ecosystem manageable
without flooding any single agent’s context remains open.

\paragraph{Distributed compute solves a different layer.}
Distributing computation across clusters and cloud
infrastructure is well-studied.
Ray~\cite{Moritz2018Ray} provides task-parallel and actor-based
computation, Pegasus~\cite{DEELMAN201517} maps workflow
descriptions onto distributed resources with provenance
capture, and Parsl~\cite{Babuji2019Parsl} augments Python with
parallel constructs that scale to supercomputer-class
infrastructure. These systems schedule tasks whose definitions are known in
advance. Making heterogeneous capabilities discoverable and
invocable by agents that do not know where those capabilities
run, or what capabilities exist, is a separate problem.

\paragraph{AI-for-science platforms occupy specific layers.}
Domain-specific agentic systems for
chemistry~\cite{Boiko2023,Bran2024} and manuscript
generation~\cite{Lu2026,Yamada2025} build purpose-built
infrastructure per workflow, and experiment management
platforms track results for human researchers but do not
provide infrastructure through which agents discover and
compose capabilities at runtime.

Academy~\cite{Pauloski2025EmpoweringSW} provides
middleware for deploying stateful agents across
federated HPC infrastructure, integrating with
executors like Parsl~\cite{Babuji2019Parsl} and
Globus Compute. Academy is Python-native by design
and
shares K\={A}DI’s diagnosis that existing frameworks are inadequate
for scientific infrastructure. Academy and K\={A}DI occupy different
layers: an Academy deployment could register as a capability on
a K\={A}DI broker, becoming reachable by every agent in a
participating lab through the same interface used for every
other capability. Gao et
al.~\cite{gao2025democratizingaiscientistsusing} present
ToolUniverse, an ecosystem of over 600 tools for building AI
scientists, with an MCP-based interaction protocol evaluated on
a drug discovery case study. ToolUniverse standardizes tool
access within its ecosystem. A ToolUniverse MCP server could
similarly register on a K\={A}DI broker, making its tools reachable
by every agent on the network alongside capabilities such as
decentralized compute.

In the information systems literature,
Dumas et al.~\cite{10.1145/3576047} argue that process-aware
AI systems require shared infrastructure for coordination,
monitoring, and governance rather than ad-hoc integration.
Zoubek et al.~\cite{10.1145/3712014} propose a service
architecture for synchronizing research data management across
institutional stakeholders, and Chau and
Xu~\cite{10.1145/3713032} survey the IS research agenda for
LLM-based systems including agentic workflows.

\paragraph{K\={A}DI’s position.}
In Wang et al.’s taxonomy~\cite{Wang2026MAS}, K\={A}DI sits below
both classical and LFM-based multi-agent systems: it is the
infrastructure layer that any agent or framework connects to.
The systems reviewed above, agent frameworks, communication
protocols, compute schedulers, AI-for-science platforms, each
occupy a specific layer. K\={A}DI is the substrate through which any of
them, and capabilities researchers have not yet built, become
composable through one interface for every participant on the
network.

\section{K\={A}DI Infrastructure}
\label{sec:infrastructure}

K\={A}DI (Knowledge and Ability Deployment Infrastructure) is
an open-source, distributed infrastructure for building,
deploying, and orchestrating autonomous AI agents across
machines and organizational boundaries. K\={A}DI handles the 
research infrastructure
capabilities (storage, compute, model inference)
that agents need across those boundaries. The
agent's own
runtime (shell, file operations, code edits) is out
of scope. The two compose without overlap, and the
boundary between them defines the engineering scope
of the infrastructure.

The design aligns with the FAIR
principles~\cite{Wilkinson2016TheFG} (abilities are
findable through broker-mediated discovery, accessible via
uniform protocol, interoperable across languages, and
reusable as versioned packages) and rests on distribution by default, location
transparency~\cite{tanenbaum2017distributed},
outbound-only connections, and infrastructure
separation from intelligence. Each is elaborated
in the subsections that follow.

\begin{figure*}
  \centering
  \includegraphics[width=\textwidth]{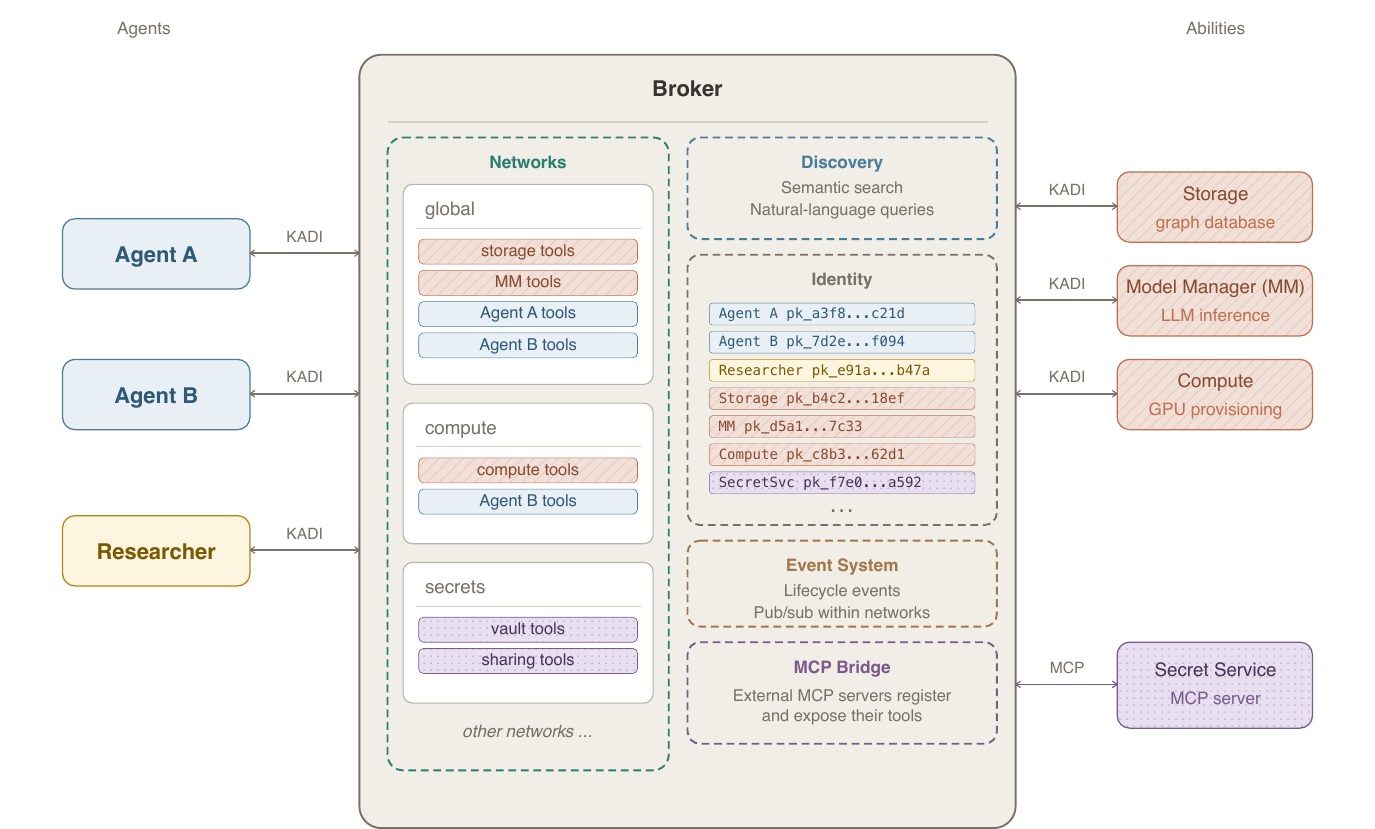}
  \caption{K\={A}DI architecture. Agents (left) and abilities
    (right) connect to the broker via bidirectional,
    client-initiated connections using the K\={A}DI protocol
    (JSON-RPC over WebSocket) or MCP. The broker organizes tools
    into networks that scope visibility: a tool registered
    on a network is discoverable only by participants who
    have joined that network. Agent~A's and Agent~B's tools
    both appear in the global network; Agent~B's tools also
    appear in compute because it participates in both. Every
    participant receives a persistent Ed25519 identity
    (shown in the Identity subsystem); every broker-mediated
    invocation is cryptographically attributable. The MCP
    Bridge allows external MCP servers, such as the Secret
    Service, to register and expose their tools to participants
    on the broker's networks. Tool boxes inside networks are
    color-matched to the participant that published them
    (diagonal pattern for native abilities, dotted pattern
    for MCP services, plain for agents). The Discovery
    subsystem supports semantic and natural-language queries
    over registered tools. The Event System provides
    lifecycle notifications and pub/sub messaging within
    networks.}
  \label{fig:architecture}
\end{figure*}

K\={A}DI organizes functionality into three layers. At the base,
\textbf{tools} are deterministic functions with no embedded
intelligence: an API call, a database query, a file operation.
Tools are defined by a name, a JSON Schema describing their input,
and a handler function. \textbf{Abilities} wrap tools with
intelligence and package them for reuse. An ability may use a
language model to select among tools, interpret results, handle
errors adaptively, or chain operations. Each ability is
characterized by a package manifest (\texttt{agent.json})
specifying its name, version, dependencies, and the tools it
exposes. \textbf{Agents} are abilities running as standalone
services connected to the broader ecosystem. The distinction is
contextual: the same code operates as a library when imported into
another project and as an independent service when deployed to a
broker. This duality enables a natural development workflow: build
and test locally, then deploy as a distributed agent without
modifying application code.

\subsection{Broker, Event System, and Networks}
\label{sec:broker}

Brokers are the coordination layer of K\={A}DI deployments.
When an ability connects to a broker, it registers the
tools it provides. Other agents connected to the same
broker can then discover and invoke those tools without
knowing which agent provides them or where that agent
runs. The broker routes requests to an appropriate
provider and returns results transparently, though agents
can specify a preferred provider when needed.
Brokers speak both the native K\={A}DI protocol (JSON-RPC
2.0~\cite{jsonrpc2} over WebSocket~\cite{rfc6455}) and
the Model Context Protocol. This
dual-protocol support operates in both directions: any
MCP-compatible client (such as Claude Desktop) can connect
to the broker and invoke tools provided by K\={A}DI agents,
and the broker can connect as a client to existing MCP
servers, listing their tools and re-exposing them to K\={A}DI
agents with the same discovery, network scoping, and
identity that native abilities receive. In the demonstration described in
Section~\ref{sec:cases}, an Akash Network
MCP server was integrated through this mechanism, its
tools becoming discoverable alongside native K\={A}DI
abilities without modification to any agent.

\begin{figure}
  \centering
  \includegraphics[width=\columnwidth]{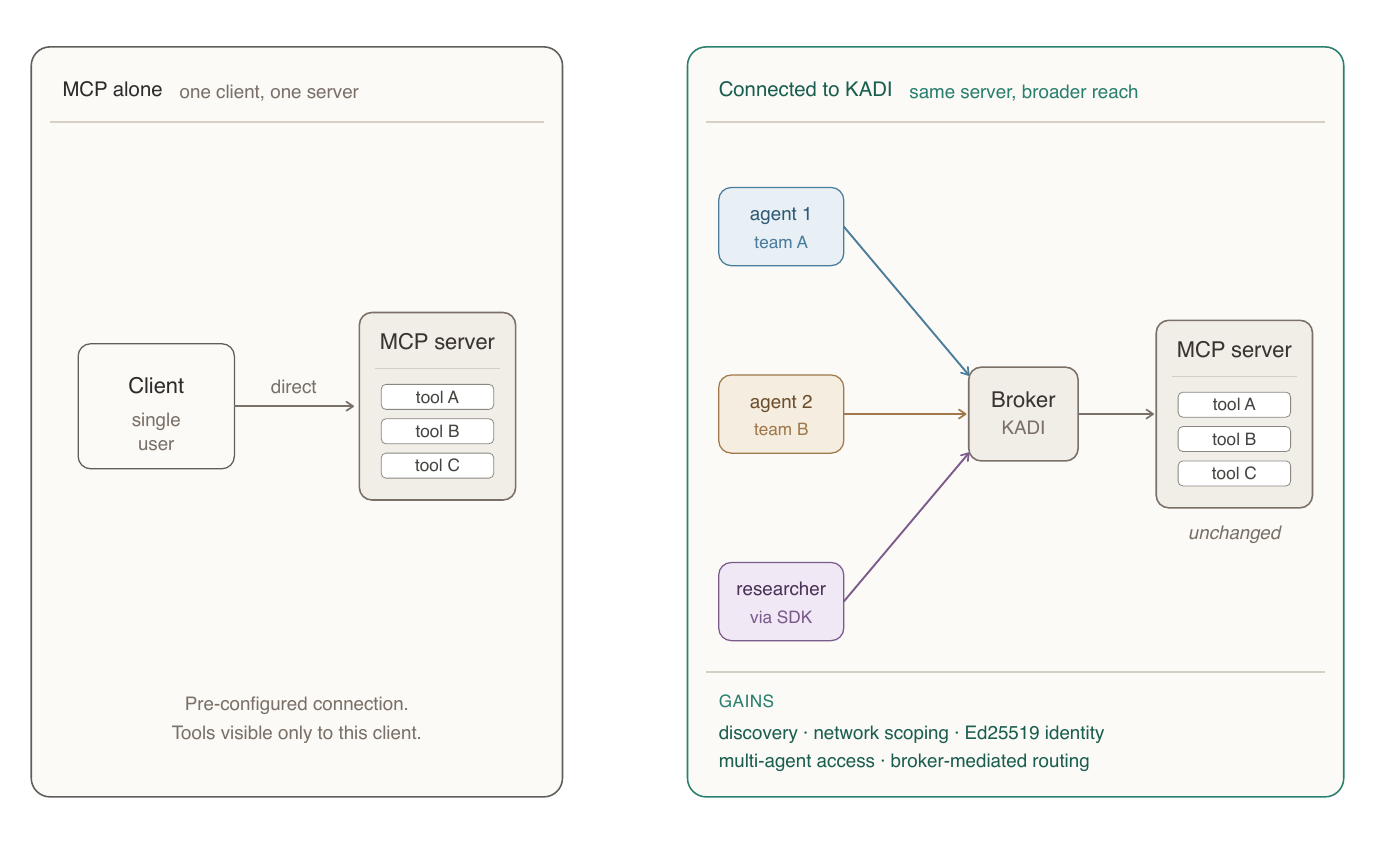}
  \caption{An MCP server before and after connecting to
    the K\={A}DI broker. Left: standard MCP topology where a
    single client reaches the server through a direct,
    pre-configured connection. Right: the same server,
    unchanged, connected through the broker. Multiple
    agents from different teams and a human researcher
    using the SDK all reach the server's tools through
    the broker, which adds runtime discovery (agents find
    tools by querying, not by pre-configuration), network
    scoping (the operator controls which participants see
    which tools), and Ed25519 identity (every invocation
    is cryptographically attributable). The MCP server
    required no modification. K\={A}DI does not replace MCP;
    it extends the reach of existing MCP servers by
    connecting them to a shared, governed network where
    both agents and human researchers are participants.}
  \label{fig:mcp-bridge}
\end{figure}

Each broker organizes its namespace into
\textbf{networks}, which serve as access control
boundaries. When agents connect, they specify which
networks to join, and they can only discover and invoke
tools registered on those networks. This mechanism
provides governance over agent capabilities without
requiring complex role-based policies: the researcher
deploying the agent decides which networks it joins, and
the broker enforces visibility accordingly. By
default, the agent does not need to know which
provider handles a request, where it runs, or what
language it is written in.

The broker publishes lifecycle events when agents connect,
disconnect, or register new tools. Authorized observers
can subscribe to this stream to reconstruct the current
state of participants, tools, and networks on the broker,
providing administrative oversight without separate
monitoring infrastructure. Agents can also publish and
subscribe to events within the networks they have joined,
enabling coordination between participants as a built-in
property of the architecture. The supplementary
materials include topology visualizations captured
from the broker's event stream, showing real-time
administrative visibility into connected participants,
networks, and registered tools.

\subsection{SDK and Cross-Language Composition}
\label{sec:sdk}

K\={A}DI exposes one mechanism for loading abilities, with
three composition modes that differ in deployment but
present an identical invocation interface.
\emph{Native} loading imports the ability directly into
the caller's process for maximum performance.
\emph{Stdio} loading runs the ability as a subprocess
communicating over standard input/output, following the
precedent of the Language Server
Protocol~\cite{lsp}. \emph{Broker} loading invokes the
ability through a broker for fully distributed
operation, in the lineage of polyglot microservice
architectures~\cite{8354433}. An ability written in
Python can be called from a TypeScript agent; an ability
running on a remote machine can be called the same way
as one imported in-process. The choice of mode is a
deployment decision, not an application-code change.
Human researchers use the same SDK to invoke broker
capabilities programmatically, accessing the same tools
agents use.
Table~\ref{tab:loading-modes} summarizes the three modes
and their tradeoffs. All three deployments in this
paper used broker loading, as the workflows required
distributed infrastructure.

\begin{table}[h]
  \centering
  \caption{Connection mode tradeoffs. Each mode presents
    the same invocation interface. The choice depends on
    deployment requirements, not application code.}
  \label{tab:loading-modes}
  \begin{tabular}{lccc}
    \hline
    & \textbf{Native} & \textbf{Stdio}
      & \textbf{Broker} \\
    \hline
    Cross-language  & No  & Yes & Yes \\
    Cross-machine   & No  & No  & Yes \\
    Multi-agent     & No  & No  & Yes \\
    \hline
  \end{tabular}
\end{table}

\subsection{Distributed Transparency and Sovereign
  Deployment}
\label{sec:distributed}
A core design choice is that only brokers
require public network addresses. Agents and abilities
connect outbound to brokers; brokers never initiate
connections to agents. Agents can operate behind
corporate
firewalls, on residential networks, or inside restrictive
cloud security groups without requiring open ports or VPN
configuration. The practical consequence is that
distributed agent systems can be assembled by small teams
without enterprise networking infrastructure.

\begin{figure}
  \centering
  \includegraphics[width=\columnwidth]{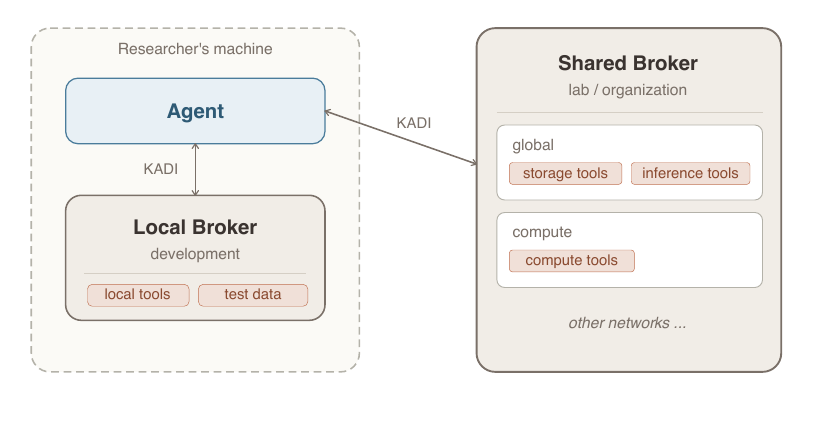}
  \caption{An agent connecting to two independent
    brokers simultaneously. The researcher runs a local
    broker on their own machine for development, while
    the same agent also participates in the lab's shared
    broker. The researcher controls which capabilities
    remain local and which are published to shared
    infrastructure. Both connections use the same JSON-RPC-based
    K\={A}DI protocol.}
  \label{fig:multi-broker}
\end{figure}

K\={A}DI can be deployed on user-controlled
infrastructure
(Figure~\ref{fig:multi-broker}) or on third-party
cloud providers. The
supplementary materials include a screenshot of an
independent broker instance deployed on DigitalOcean
by another lab member. K\={A}DI also
integrates natively with Akash
Network~\cite{akash-network,akash-econ-2020}, a
decentralized compute marketplace, enabling deployment
where no cloud provider account is required and no single
entity controls access to the infrastructure. An agent
can connect to multiple independent brokers
simultaneously (Figure~\ref{fig:multi-broker}): a
researcher may run a local broker under their own
control while also participating in the lab's shared
broker, choosing which capabilities to develop locally
and which to publish to shared infrastructure.

\subsection{Provenance as Architectural Byproduct}
\label{sec:provenance}
Every tool invocation that crosses the broker
carries a
persistent
Ed25519~\cite{DBLP:journals/jce/BernsteinDLSY12}
cryptographic identity. Each agent's identity is derived
deterministically from its public key and remains stable
across sessions, so invocations from the same agent are
attributable even if the agent reconnects. The broker
tracks each invocation with a correlation identifier, the
caller's identity, the tool name and parameters,
timestamps, duration, and completion status. When the
broker forwards a request to a provider, it injects the
caller's cryptographic identity into the request
metadata, making the full invocation chain attributable
end-to-end. Provenance records are a natural byproduct of
the broker-mediated architecture, not a separate
instrumentation layer that must be configured and
maintained.

The provenance literature has established formal models
for representing causal chains in workflows, from the
Open Provenance Model~\cite{MOREAU2011743} to the W3C
PROV standard~\cite{Belhajjame2013PROVDMTP}. Established
systems such as Pegasus~\cite{DEELMAN201517} capture
provenance through per-task monitoring instrumentation,
and recent work extends provenance to the agent loop
itself~\cite{Souza2025PROVAGENTUP} and to interactive
analysis of runtime provenance
data~\cite{10.1145/3731599.3767582}. K\={A}DI captures
provenance at the broker boundary automatically, without
requiring agents to adopt a specific provenance
framework.

This provenance covers broker-mediated invocations. Local
operations (shell commands, file edits, code changes) are
recorded by the agent harness in its own execution trace
but do not cross the broker. Together, the two layers
provide end-to-end provenance: the broker records what
crossed the infrastructure boundary, and the harness
records what happened locally.

\section{Deployments}
\label{sec:cases}

We demonstrate K\={A}DI on three ongoing research projects,
each in a different domain with different infrastructure
requirements, using the same K\={A}DI instance for all
three:
the same broker, the same shared storage infrastructure,
the same agent harness, and the same K\={A}DI extension. In
each case the agent received an experiment description file
and a broker address. It was not prescribed which tools to
use; it discovered and leveraged capabilities through the
infrastructure as its task required.

\begin{figure}
  \centering
  \includegraphics[width=\columnwidth]{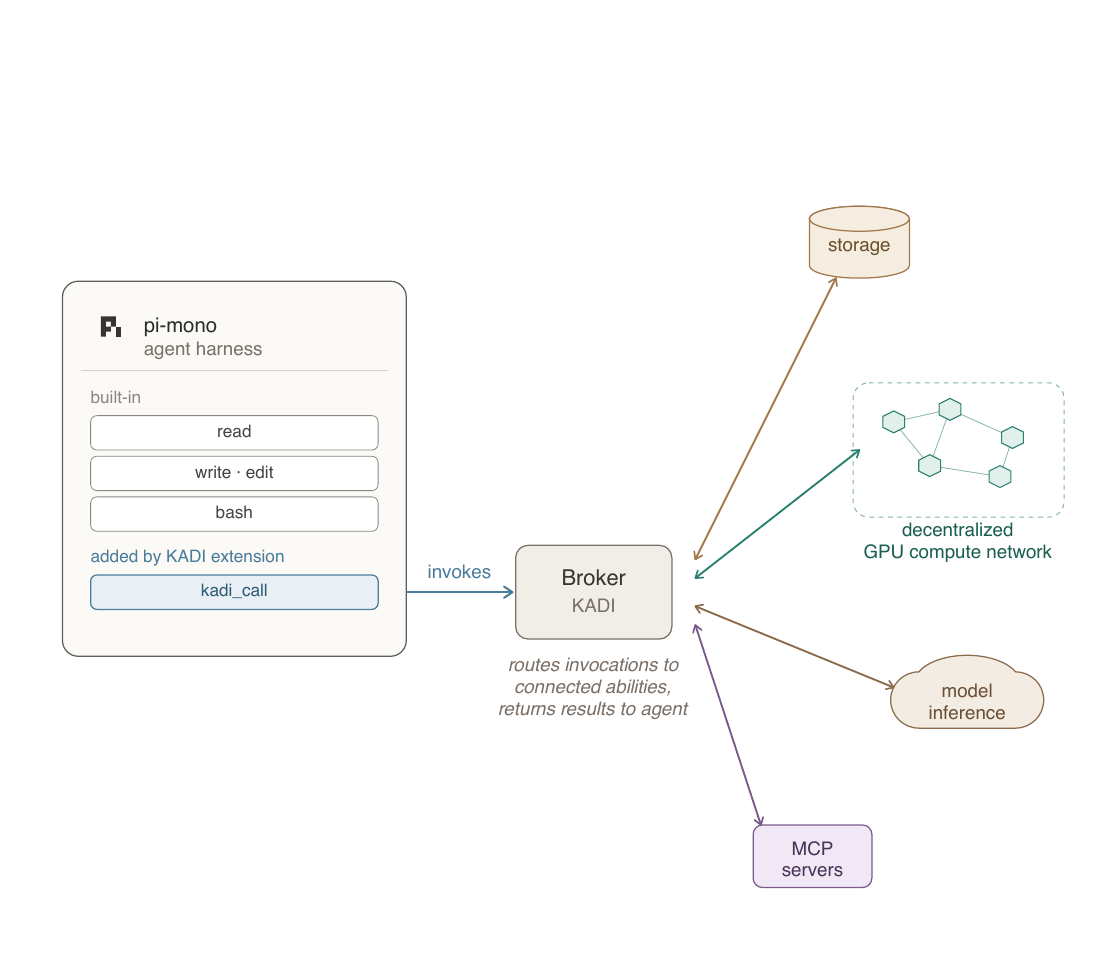}
  \caption{Agent harness architecture used in all three
    deployments. The agent runs inside pi-mono, an
    open-source coding harness providing built-in tools
    for file operations, editing, and shell access. A
    single K\={A}DI extension adds one tool
    (\texttt{kadi\_call}) through which the agent
    requests any capability on the network; the broker
    routes each request to the appropriate ability and
    returns the result. Through this one tool, the agent
    accesses storage abilities, the entire Akash
    decentralized compute network for on-demand GPU
    provisioning, model inference across cloud and
    self-hosted providers, and any MCP server connected
    to the broker. The left side of the diagram is the
    agent harness; the K\={A}DI extension (highlighted) is
    the only component we wrote. The right side is the
    capability surface the agent gains through that
    single extension. The same capabilities are also
    accessible programmatically through the K\={A}DI SDK,
    enabling human researchers to invoke the same tools
    from their own code.}
  \label{fig:harness}
\end{figure}

All agents ran inside the pi-mono agent
harness~\cite{zechner_pi_mono}, an open-source coding agent
providing built-in file, shell, and editing operations. We
wrote two extensions for the harness: an SSH extension for
remote machine access, and the K\={A}DI extension shown in
Figure~\ref{fig:harness}, providing one tool
(\texttt{kadi\_call}) through which the agent accessed
every capability on the network. Abilities connect to the
broker over the K\={A}DI protocol or via MCP; the language they are written in is
transparent to the agents that invoke them. The
experiment descriptions given to each agent and the
complete execution traces are released as
supplementary materials.

\subsection{Database Migration}
\label{sec:case-migration}

A collaborator had built a knowledge graph of 2,281
entities and 3,328 relationships as part of a
research project, stored in a Neo4j instance that had
reached its free-tier storage limits. The researcher needed
this graph migrated into the lab's shared ArcadeDB
instance, preserving all vertices, edges, and their
properties. The agent received the source data as a JSON
export, an experiment description file, and a broker
address. The task required storage abilities only: schema
creation, data import, and query validation.

The agent's first actions were discovery calls. It issued
10 queries to the broker before executing its first write
operation, requesting available tools, tool documentation,
and guidance on SQL syntax from the database's built-in
assistant. It then designed a schema, created the target
database, and began the migration. The full process ran
end-to-end in approximately 22 minutes, from the agent's
first discovery call to its final verification query. The
agent migrated 2,281 vertices and 3,328 edges, matching the
source dataset exactly. It encountered 12 errors during
execution and recovered from all of them autonomously,
including a missing-toolchain fallback to Node.js native
HTTPS and a self-diagnosed edge-migration gap (83 of
3,328 edges initially) that it repaired by replaying the
missing relationships. The target database server is shared
infrastructure used by other agents and services in the
lab; the agent created its own database and confined its
writes there, leaving all other databases untouched. Every
operation, from schema creation through the repair pass,
used the same broker invocation the agent would use for any
other capability on the network.

Data migration is a recurring research chore. Researchers
either do it manually each time or write bespoke scripts
that rarely outlive the project they were written for.
Through K\={A}DI, the agent completed the migration through
storage abilities that were already on the broker before
the migration began and remain on the broker after it
finished. The next researcher whose agent needs to create a
database, import data, or run queries will discover and use
the same abilities without re-engineering them. The
migration happened once. The capabilities it used persist
for every subsequent workflow, every subsequent agent, and
every subsequent researcher on the network. A workflow
built once helps once. A capability published once
accumulates.

\subsection{Training with Dynamic Compute}
\label{sec:case-training}

A collaborator was training neural network models to
predict physical system dynamics from simulation data. The
codebase supported six model architectures and four
simulated environments, and running experiments required
GPU hardware not available locally. Three agents, GPT-5.4 (OpenAI), Kimi-K2.6-thinking
(Moonshot), and Claude Sonnet 4.6 (Anthropic), were
deployed one after another to demonstrate agents
building on prior work discovered through the
broker. Each received the same experiment
description file and the same broker address. The task
required storage and dynamically provisioned compute.

The three agents ran independently with no shared
runtime. Each began with a
discovery phase: the first agent issued 8 consecutive
discovery calls covering compute provisioning, database
operations, and SSH access; the second and third
issued 10 and 4 respectively, each time querying
the broker for
prior work left by earlier agents. The decentralized
GPU marketplace was reachable by the same
\texttt{kadi\_call} invocation used to read the database.
From the agent's side, provisioning a GPU container was
indistinguishable from any other capability on the broker.

\begin{figure}
  \centering
  \includegraphics[width=\columnwidth]{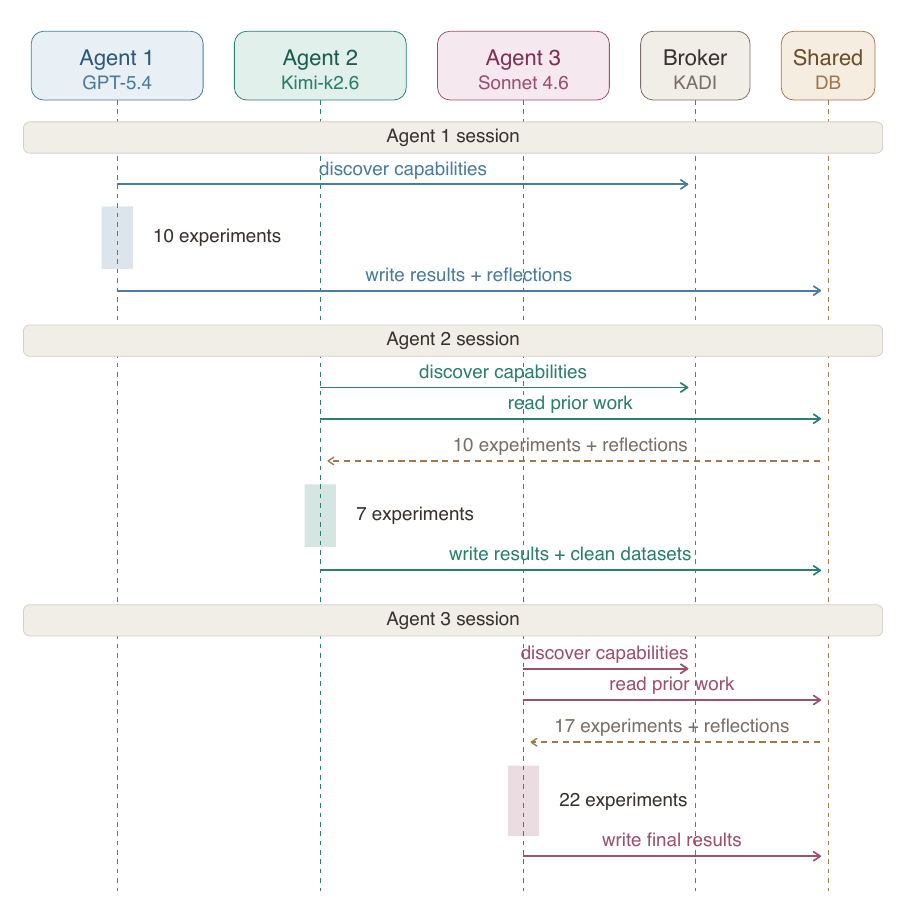}
  \caption{Cross-agent continuity in the training case.
    Three agents from different model providers (GPT-5.4
    from OpenAI, Kimi-K2.6 from Moonshot, Claude Sonnet
    4.6 from Anthropic) ran independently on the same
    task, each in its own session with no shared
    runtime. Each began with a
    discovery phase (8, 10, and 4 broker queries
    respectively). Agent~1 found no prior work and
    established the initial experiment set. Agents~2
    and~3 each read the full record of prior experiments
    and reflections from the shared database and decided
    independently what to investigate next: Agent~2
    identified that Agent~1's results were confounded by
    observation noise and generated clean datasets;
    Agent~3 identified two untested architectures and
    ran a systematic sweep covering all six
    architectures across all four environments. Every
    interaction between an agent and the shared database
    was mediated by the broker, which routed each
    request to the database ability and returned the
    result. The agents also provisioned GPU compute
    through the same broker (omitted from diagram for
    clarity). No agent accessed the database directly;
    no agent communicated with another agent.}
  \label{fig:case2-sequence}
\end{figure}

The first agent ran 10 experiments across three
environments, evaluated its results after each run, and
recorded both findings and open questions in the shared
database. The second agent's first broker calls were
queries reading the first agent's stored data: it retrieved
all prior session metadata, all ten experiment records, and
the five most recent reflections. It then identified that
observation noise in the training data was confounding
comparisons across model architectures, generated clean
datasets with zero observation noise, and ran 7 targeted
experiments, extending to a fourth environment (three-body
gravitational dynamics) that the first agent had not
attempted. The third agent retrieved all 17 prior
experiments and reflections from both predecessors. Its
reasoning trace shows explicit gap analysis: it noted that
LSTM and velocity model architectures had never been tested
across any environment and that no experiments had been run
at extended training durations. It systematically filled
both gaps, running 22 experiments covering all six
architectures across all four environments at both 25 and
50 epochs. It also recognized a recurring code bug that
prior agents had encountered and already patched. In total,
the three agents ran 39 experiments over approximately 153
minutes of combined execution
(Figure~\ref{fig:case2-sequence}).

Each agent was instructed to check the shared database for
prior work before starting, but what to do with what it
found was not specified. Because all experiment records and
reflections were stored in a shared database accessible
through the same broker interface the agent used for every
other operation, building on a predecessor's work required
no special tooling, no data export, and no manual handoff.
What occurred across these three agents resembles
what Kitcher~\cite{kitcher1990division} calls the
division of cognitive labor, enabled by
broker-mediated discovery: prior work reachable
through the same interface used for every other
capability. Agent~2 identified a methodological
confound in Agent~1's results that Agent~1 had not
detected. Agent~3 identified two model
architectures that neither predecessor had tested.
Each agent, given the same task with no prescribed
workflow and no shared runtime, made different
research choices and produced complementary rather
than redundant contributions. Hao et al.~\cite{Hao2026} document that AI
tools narrow collective scientific focus by concentrating
work in data-rich areas. The mechanism these three agents
demonstrated runs in the opposite direction: shared
infrastructure preserves the methodological diversity its
participants bring, because the cost of building on prior
work is reduced to a database query.

\subsection{Automated Psychometric Experiment}
\label{sec:case-experiment}

Education researchers collaborating with our lab
had developed a psychometric instrument
designed to measure the natural number bias in
children~\cite{Reinhold2020}, and wanted to investigate
whether the same bias appears in language models. The
researcher needed this instrument administered to six
language models: four closed-source models from two
providers (OpenAI and Anthropic) and two open-source models
available via ollama (Qwen 3.5 27B and Gemma 4 26B), under
two experimental conditions (a baseline with no priming and
a condition where the model was given a persona that mimics
the reasoning bias the instrument measures), with thirty
trials per item per model per condition to ensure
statistical reliability.

The agent received the same inputs: an experiment
description file and a broker address. The task required
all three ability families simultaneously: compute (GPU
containers for self-hosted model inference, provisioned on
demand from the same decentralized marketplace as the
previous deployment), model inference (a gateway
routing requests
to multiple cloud providers, handling provider-specific
authentication and rate limiting transparently), and
storage (the same shared graph database used in both
previous deployments). The agent issued 9 discovery calls and
used 12 distinct broker-exposed tools. It collected 14,400
trial responses in approximately 105 minutes. Only 2 of
14,400 responses were unparseable (99.99\% parse rate). The
agent recovered
from 14 execution errors, including SSH disconnections and
background process failures on the ephemeral compute
machine. It managed an A100 GPU session over approximately
two hours, handling 8 SSH reconnections and adapting to
provider instability.

This research would not have been undertaken without
K\={A}DI. The collaborators
had neither the infrastructure nor the engineering
bandwidth to orchestrate cross-provider inference,
on-demand GPU provisioning on a decentralized
marketplace, and 14,400 counterbalanced trials. The
compute, model inference, and storage capabilities the
agent used in this deployment were not built by the
collaborators; they were published by other lab
members and available on the broker. The
collaborators' research question became tractable
because
the broker absorbed the operational complexity, leaving
the agent free to enforce the protocol's methodological
constraints. The result was not just an enabled experiment but a
methodologically rigorous one: 14,400
counterbalanced trials and a 99.99\% parse rate. In the resulting grant proposal, the LLM
comparison arm now sits
co-equal with the human study rather than appended as
future work. K\={A}DI's value here is not acceleration; it
is that the broker absorbed the operational complexity
that would otherwise have made this research arm
intractable for a group without engineering staff.

Across the three deployments, two cross-cutting
observations follow from the execution traces: how
agents navigated the broker's tool surface
(Section~\ref{sec:composition}) and how the same
infrastructure served all three workflows without
reconfiguration (Section~\ref{sec:reuse}).

\subsection{Discovery and Composition}
\label{sec:composition}

Section~\ref{sec:related-work} identified the open question
of how to keep a growing, multi-contributor tool ecosystem
navigable without flooding any single agent's context. At
the time of the demonstration, the broker hosted 161 tools across
6 networks from 17 connected agents. Across all five runs,
the agents discovered and used 18 distinct tools (ranging
from 7 to 12 per run), as verified by the execution
traces. The remaining tools were never surfaced: network
scoping restricted visibility to joined networks, and the
broker's progressive discovery mechanism let agents ask
natural-language questions (e.g., ``what tools can help me
provision GPU compute?'') and receive filtered, ranked
results rather than a complete catalog.
Table~\ref{tab:tool-surface} summarizes the tool surface
per run. The effective working surface of 7--12 tools per
run, out of 161 available, was achieved without any
per-agent retriever; the structural mechanism is the
broker. Across all five runs, no agent specified a
provider, a host, or a language for any tool it used;
each invocation went through the same
\texttt{kadi\_call} interface regardless of where the
ability ran or what language it was written in. The
broker's network scoping and progressive discovery
kept each agent's working surface small even as the
catalog grew.

\begin{table}[h]
  \centering
  \caption{Broker tool surface per run. The broker hosted
    161 tools across 6 networks from 17 connected agents
    at the time of the demonstration. Each agent was given no
    tool list; it discovered capabilities through the
    broker's discovery mechanism. Network scoping
    (column~2) restricted each agent's visibility to
    joined networks. The rightmost
    two columns show the contrast: the number of distinct
    broker-exposed tools each agent actually used versus
    the 161 available. Across all five runs, agents used
    18 distinct tools (11\% of the catalog). Data
    verified from execution traces included in the
    supplementary materials.}
  \label{tab:tool-surface}
  \begin{tabular}{lccc}
    \hline
    \textbf{Run}
      & \textbf{Networks}
      & \textbf{Broker tools}
      & \textbf{Available} \\
      & \textbf{joined}
      & \textbf{used}
      & \textbf{on broker} \\
    \hline
    Case 1: Migration        & 1 & 11 & 161 \\
    Case 2: Training (Ag. 1) & 3 & 8  & 161 \\
    Case 2: Training (Ag. 2) & 3 & 7  & 161 \\
    Case 2: Training (Ag. 3) & 3 & 7  & 161 \\
    Case 3: Experiment       & 3 & 12 & 161 \\
    \hline
  \end{tabular}
\end{table}

\subsection{Multi-Tenant Reuse}
\label{sec:reuse}

All three deployments above ran on the same
K\={A}DI instance,
self-hosted on a lab server with no external
dependencies beyond the Akash compute marketplace and
the cloud model providers used in the third deployment. The storage
abilities the agent used in the first deployment were the
same abilities it used in the second and third. No
reconfiguration was required between deployments. The
same ArcadeDB server hosted all three, each deployment
writing to its own database. 
The experiment agents were not the only
participants on the broker: abilities published by
other lab members were running concurrently on the
same instance, and the experiment agents operated
alongside them without interference. The
observations across all three deployments were
identified through manual inspection of the
complete execution traces. The supplementary
materials include these traces for independent
verification, along with topology visualizations
from multiple independent broker deployments,
each shaped by the needs of its participants.

\section{Discussion}
\label{sec:discussion}

\subsection{When Sharing Is the Default, Contributions Compound}
\label{sec:compounding}

Star and
Ruhleder~\cite{StarRuhleder1996} observe that in
networked infrastructure, each new participant increases
the resources available to every other participant. The
broker instantiates this: each new ability increases the
capability surface for every participant with access,
without per-user configuration.

Ethnographic studies of scientific cyberinfrastructure
have shown that sharing in conventional distributed
projects requires extensive human coordination across
policies, standards, and
tools~\cite{10.1145/1180875.1180950}. Edwards et
al.~\cite{Edwards2009IntroductionAA} identify the
``gateway problem'' as central to infrastructure
evolution: isolated systems interoperate only when gateway
technologies bridge them. In K\={A}DI, the broker serves this
gateway function, and the human coordination cost is
absorbed into the technical layer: JSON Schema on each
tool serves as the standard, network scoping serves as the
access policy, and broker-mediated discovery replaces
per-user documentation. Sharing is the default, and
governance is built into the sharing mechanism. A
researcher publishing an ability decides, per tool, which
broker networks that tool appears on; the researcher
deploying an agent decides which networks that agent may
join. The broker enforces both sides.

The database migration in
Section~\ref{sec:case-migration} is one instance of this
pattern: when a capability is published to the broker, the
cost of sharing does not scale with the number of
beneficiaries. When an existing ability on the network
improves, every participant benefits from the improvement
without reconfiguration. The unit of contribution shifts
from the workflow a researcher builds to the capability
they publish to shared infrastructure, because only the
latter compounds. Because the broker does not
distinguish between human and agent contributors,
this compounding extends to both. A researcher
using the K\={A}DI SDK can read an agent's stored
results and continue the work with the same tools.

\subsection{Participant Diversity Preserved at the
  Infrastructure Layer}
\label{sec:diversity}

Messeri and
Crockett~\cite{Messeri2024ArtificialIA} argue that the
proliferation of AI tools in science risks creating
``scientific monocultures'' in which dominant methods
crowd out alternative approaches. Empirical work has
confirmed this concern: Hao et
al.~\cite{Hao2026} analyze 41.3 million papers across
natural science disciplines and find that AI adoption
expands individual scientists' output but contracts the
collective breadth of topics studied. Anderson et
al.~\cite{10.1145/3635636.3656204} show at the mechanism
level that different users of the same LLM produce more
semantically similar ideas than users of alternative
tools.

The training case
(Section~\ref{sec:case-training}) offers suggestive
evidence that shared infrastructure may counter this
mechanism at small scale. Three agents from three
different model providers, given the same task with no
prescribed workflow and no shared runtime, made different
research choices and produced complementary rather than
redundant contributions. The broker delivers capabilities
but exerts no opinion on which models, tools, or
research directions agents pursue, separating capability
delivery from scientific methodology.

We do not claim that infrastructure alone resolves the
convergence pressure Hao et al.\ document at the scale of
millions of papers. The finding is suggestive at small
scale: three agents, three providers, one task. Where a
per-agent integration model homogenizes contributions to
whatever each model defaults to, broker-mediated
capability sharing makes prior work cheap to discover and
extend, leaving each new participant free to contribute
against the gaps they identify. Whether this property
meaningfully affects diversity at the scale Messeri and
Crockett describe remains an open empirical question.

\subsection{Provenance and Reproducibility at the
  Architectural Boundary}
\label{sec:provenance-discussion}

The adoption of ML methods in scientific research has been
accompanied by documented failures of validity,
reproducibility, and
generalizability~\cite{doi:10.1126/sciadv.adk3452}.
Consensus reporting standards now identify detailed
records of computational infrastructure, data provenance,
and modeling decisions as essential for reproducible
ML-based
science~\cite{Pineau2020ImprovingRI,doi:10.1126/sciadv.adk3452}.
K\={A}DI's broker captures a subset of these records
automatically: the identity of the agent invoking each
capability, the parameters of each invocation, and the
order of operations, without requiring authors to remember
or curate them. Every tool invocation is attributable to a
persistent cryptographic identity. Across the 923 tool
calls in this paper's demonstration, the broker
captured
39\% under cryptographic attribution; the remaining 61\%
were local harness operations, recorded in the agent's
execution trace but not crossing the broker. The complete
execution
traces, the shared experiment records, and the
experiment descriptions together form an audit
trail that
allows any workflow to be inspected after the fact.

K\={A}DI fulfills Chan et
al.'s~\cite{chan2025infrastructure} attribution function
as a consequence of operational design rather than as an
instrumented add-on: every broker-mediated invocation is
attributable to a persistent cryptographic identity by
virtue of how the infrastructure works. Following Pineau et al.'s
terminology~\cite{Pineau2020ImprovingRI}, K\={A}DI provides
infrastructure that supports the conditions for
reproducibility by recording what was done, with what
tools, in what order. Whether reproducibility is achieved
depends on factors outside the infrastructure's control:
identical model versions, hardware-level numerical
determinism, and stable infrastructure state. This
governance extends to deployment boundaries, where a
researcher may run a local broker under their sole
control while participating in a shared broker
(Figure~\ref{fig:multi-broker}), choosing which
capabilities remain private and which are published
to the network.

\subsection{Scope and Trade-offs}
\label{sec:tradeoffs}

The broker is a single point of coordination: agents
depend on broker availability for distributed operation.
This centralization is a design choice that enables
central discovery, access control, and provenance without
requiring agents to maintain peer-to-peer connections. The
dependency can be mitigated through broker replication, and
abilities loaded natively or via stdio operate without any
broker at all. All three deployments ran on a
single
broker instance representing one research lab. K\={A}DI supports agents connecting to multiple
independent brokers simultaneously, enabling
cross-organizational federation, but this was
not demonstrated in the present work.

The substrate the broker provides is open-ended. What
registers as a capability is whatever runs and connects.
The properties demonstrated here (compounding, participant
diversity, enablement) are properties of broker-mediated
capability sharing, not of these particular capabilities.

\section{Future Work}
\label{sec:future-work}

Three extensions follow naturally from this work. First,
the cross-agent continuity demonstrated in
Section~\ref{sec:case-training} used storage primitives
alone; a cross-agent, cross-session memory layer that
distills prior experience rather than querying raw records
would let agents accumulate research intuition over
time~\cite{10.1145/3748302,10.1145/3586183.3606763},
building on recent work in collaborative agent memory with
provenance and access
control~\cite{Rezazadeh2025CollaborativeMemory}. Second, 
scaling to larger fleets of concurrent
agents on related problems would exercise the
broker's coordination capacity beyond what three
agents demonstrated. Third, all three
deployments ran on a single broker representing
one lab;
cross-organizational federation, where agents connect
to multiple independent brokers, would extend the
capability ecosystem across institutional
boundaries.

\section{Conclusion}
\label{sec:conclusion}

K\={A}DI is the infrastructure layer through which agent
frameworks, tool catalogs, federated compute platforms,
and MCP servers become composable through one interface
for every agent and human researcher on the network. We
demonstrated this on three ongoing research projects,
where
a constant integration surface absorbed growing
capability complexity and agents from different model
providers built on each other's stored results.
Experiment descriptions,
execution traces, and broker topology
visualizations are included as supplementary
materials. The K\={A}DI source code is
available.\footnote{https://gitlab.com/humin-game-lab/kadi}

%%
%% Acknowledgments
\begin{acks}
Claude was used to help draft and refine prose across sections from
author-provided outlines and analyses. All research design, analyses,
claims, and citations are the authors' own and were independently verified.
\end{acks}

%%
%% The next two lines define the bibliography style to be used, and
%% the bibliography file.
\bibliographystyle{ACM-Reference-Format}
\bibliography{tmis-kadi}

\end{document}